%% file: main.tex
\documentclass[11pt]{article}
\usepackage[margin=1in]{geometry}
\usepackage{amsmath,amssymb,amsthm}
\usepackage{booktabs}
\usepackage{graphicx}
\usepackage[hidelinks]{hyperref}
\usepackage[round]{natbib}

\usepackage[expansion=false]{microtype}
\newtheorem{proposition}{Proposition}
\newtheorem{lemma}{Lemma}
\newtheorem{corollary}{Corollary}

\newtheorem{assumption}{Assumption}

\newcommand{\Ehat}{\widehat{E}}
\newcommand{\Rbar}{\bar{R}}
\newcommand{\cvar}{\mathrm{CVaR}}
\newcommand{\R}{\mathbb{R}}

\title{How Fair Can Auto-Deleveraging Be Without Increasing Risk?}
\author{Pranay Anchuri\\Offchain Labs\\\texttt{panchuri@offchainlabs.com}}
\date{}

\begin{document}
\maketitle

\input{sec_abstract}
\input{sec_intro}
\input{sec_model}
\input{sec_programs}
\input{sec_data}
\input{sec_frontier}
\input{sec_axioms}
\input{sec_audit}
\input{sec_discussion}
\input{sec_related}

\bibliographystyle{plainnat}
\bibliography{refs}

\input{sec_appendix}
\end{document}

%% file: sec_abstract.tex
\begin{abstract}
Perpetual futures are derivatives that have no expiry. They allow traders to go long or short on an asset by depositing some equity against a position. During extreme price movements, the price moves more rapidly than the exchange can close the positions. In this scenario, exchanges forcibly close winning positions to cover the losses. This is called auto-deleveraging. The primary questions faced by the exchange then are which accounts to cut, how much to cut, and how fair the cuts are. Campbell et al.\ showed how to cut the positions so as to minimize the risk to the exchange. Schlegel and Mamageishvili derived a family of rules from axioms that capture desirable properties of deleveraging. We ask a related question. Given a constraint on the maximum risk, what is the fairest way that the exchange can cut the positions? We show that every rule in the homogeneous family with a finite parameter solves a convex optimization problem with one penalty per account. Our formulation adds a constraint on the risk and minimizes the position-weighted variance of the percentage cuts. At minimum risk, our rule is consistent. If the minimum risk is zero, it is also split-proof.

On 10 October 2025, Hyperliquid, a decentralized exchange, forcibly closed short positions in 67 markets in a little over a minute. We study the 18 largest of these markets, in which 544 million dollars worth of short positions were closed. We reconstructed the 39{,}482 short positions in these markets. We use the Gini coefficient to measure how unequally the positions were cut. For the rule of Schlegel and Mamageishvili with $\theta=-1$, the Gini coefficient is 0.38. Keeping the risk to the exchange the same in each of the 18 markets, we obtain a Gini coefficient of 0.02 for the price movements that followed the crash. For prices simulated using returns from the month preceding the crash and the week following it, we obtain 0.03 and 0.16, respectively. We also examined which positions Hyperliquid actually cut and by how much. For a given level of leverage, the positions held on isolated margin were cut on average 37 percentage points more than those held on cross margin.
\end{abstract}

%% file: sec_intro.tex
\section{Introduction}
\label{sec:intro}

Hyperliquid is one of the most popular venues for trading perpetual futures. On 10 October 2025, the exchange closed short positions in 67 markets within a span of just over a minute. In the 18 largest of these markets, which we study in this paper, the positions closed in the selected batches were worth \$544 million. In the hour before this event, the mark prices of the underlying assets fell by 5 to 28 percent. Because of this price drop, the equity of some of the traders holding long positions in these markets became negative. To cover the shortfall, the exchange closed some of the short positions. This process is called auto-deleveraging (ADL).

The degree to which short positions were reduced varied considerably. We call each deleveraging event in a market a \emph{batch}. Now consider all the short positions in a batch, including those that were left untouched. When the short positions were sorted by decreasing percentage cut, the top 10 percent of the initial notional accounted for 65 percent of the overall reduction on average. A similar disparity is found when the cuts are evaluated using the Gini coefficient. The average Gini coefficient of the percentage cuts was 0.83.\footnote{The initial notional of a position is its dollar value before deleveraging. Both averages are computed across the 18 markets, weighting each market by its initial short notional.}

Given the total amount by which one side of the market must be reduced, the question faced by the exchange is which positions to cut and by how much. Now consider two extremes. At one extreme, the exchange sorts the accounts based on their leverage and uses the most leveraged accounts to cover the shortfall. In this case, the entire burden of deleveraging may be borne by a small number of accounts. At the other extreme, reducing each position by the same percentage can leave the exchange exposed to larger losses on subsequent price reversals. But the burden is spread across all the accounts equally in percentage terms. In this paper, we ask how evenly the cuts can be distributed when the exchange's risk is bounded.

\citet{campbell2026risk} show that water-filling, the rule in which every account's leverage is capped at a common level, minimizes the exchange's loss in every future state. They also show that a continuum of allocations may attain the same minimum risk. Then, which of these allocations should the exchange choose? In a recent work, \citet{schlegel2026path} propose a family of deleveraging rules based on axioms. Their homogeneous family includes a set of split-proof rules that are indexed by $\theta \leq 0$. These rules interpolate between the water-filling rule and equal percentage cuts. We show that each rule in this family with finite $\theta$ gives the unique solution to a minimization problem involving a sum of convex penalties assigned one per account and subject to the overall constraint on the amount to be cut (Section~\ref{sec:programs}). Moreover, for a fixed value of $\theta$, the penalty for retaining a given amount of a position only depends on the initial position and equity of the account. It is independent of how the underlying asset price moves after deleveraging.

\textbf{Our approach.} We first fix an upper bound on the exchange's risk. This is measured as its expected uncovered loss in the worst price scenarios. We then minimize the position-weighted variance of the percentage cuts over all allocations that satisfy this bound. The distinction between specifying the form of the rule in advance and choosing an allocation directly based on the above two criteria is reminiscent of the two modeling cultures described by \citet{breiman2001two}.

Consider two short accounts at the time of ADL. The two accounts have different leverages, but both have sufficient equity to absorb a given price rebound even if neither is cut. Now, cutting the more leveraged position by a larger percentage gives the exchange no additional protection against this price movement. This larger cut can be redistributed between the two accounts without affecting the exchange's loss. In Proposition~\ref{prop:closed}, we show that for a single rebound price, the allocation with the lowest variance can be described using two cut levels. When the risk bound for this rebound price is zero and is feasible, the rule is simply (1) every account is subject to a common percentage cut and (2) any remaining position larger than what its equity covers at the rebound price is further reduced to that amount.

\textbf{Empirical findings.} We take the 39{,}482 short positions before the selected batches on Hyperliquid (Section~\ref{sec:data}). Based on the 24-hour peak in each market, only 1.6 percent of these positions would have experienced an uncovered loss had they not been cut at all. These positions only accounted for 0.7 percent of the initial notional value. Figure~\ref{fig:frontier} shows how much inequality in the cuts can be reduced keeping the same risk. Consider the axiomatic rule with $\theta=-1$. The Gini coefficient for this rule is 0.38. Matching this level of risk in each market, our allocation instead yields a Gini coefficient of 0.02 on the actual price path. When price scenarios are resampled from the asset returns during the month preceding the crash and the week following it, the corresponding Gini coefficients are 0.03 and 0.16, respectively. The difference in Gini coefficients persists even at the minimum risk bound. On the realized path, the water-filling rule yields a Gini coefficient of 0.73. Selecting the allocation with the smallest variance among all the risk minimizers reduces the Gini coefficient to 0.03 (minimizing the variance of cuts need not minimize the Gini coefficient).

Across a combination of 18 markets and three sets of price scenarios, our allocation yields a lower Gini coefficient in 50 of the 54 combinations compared to the $\theta=-1$ allocation rule. We also tested using seven fixed price rebounds ranging from 2 to 50 percent. Our allocation has a lower Gini coefficient in all 126 ($18\times7$) market-rebound pairs. At the highest rebound of 50 percent, positions that account for more than 50 percent of the initial notional would have been underwater in the absence of deleveraging. Even at this rebound, the Gini coefficient falls from 0.38 to 0.21, with matching risk levels.

\textbf{Properties of the allocation rule.} Consider a subset of accounts in a batch and ask the exchange to recover from these accounts the total amount originally cut from them. Would any of these face a different cut? We show that at the minimum risk bound (risk using the water-filling method), the answer is no for any fixed finite distribution of future prices. Note that the minimum risk can be greater than zero. This happens when the total amount to be cut is insufficient to eliminate all uncovered losses in the given price scenarios. When zero risk is attainable, a trader also cannot have a better outcome under the minimum risk rule by splitting its position and equity across multiple accounts. The distinction between zero and positive minimum risk is important in the replay scenarios. On the realized path, all profitable splits at minimum risk occurred in the ZEC market. This is the only market in which zero loss was infeasible. At intermediate risk bounds, restricting the problem to a subset of accounts changed an individual's cut by as much as 46 percentage points. On the realized path at $\kappa=0.5$, about half of the tested splits allowed the trader to retain a larger position. Even at minimum risk, reaching the same deleveraging target in two steps instead of one changed an individual account's cut by as much as 34 percentage points (Section~\ref{sec:axioms}).

\textbf{Audit of the deployed rule.} Within leverage bands, positions held on isolated margin were cut 37 percentage points more on average than positions held on cross margin. This difference between the margin types persists under four alternative measures of leverage and profitability. Isolated positions accounted for only 1.6 percent of the initial short notional (Section~\ref{sec:audit}).

%% file: sec_model.tex
\section{The deleveraging problem}
\label{sec:model}

In this section we use the single-asset, isolated-margin model of \citet{campbell2026risk} and \citet{schlegel2026path}.

\subsection{Accounts, residuals, and the target}
\label{sec:prim}

Let $N$ denote the set of accounts on the side of the market being deleveraged, at time $\tau$ of deleveraging. Account $i$ holds $q_i>0$ units of the asset and has equity $e_i>0$ dollars. The mark price of the asset is $p_\tau>0$ and the leverage of the account is $\ell_i=p_\tau q_i/e_i$.

The exchange's goal is to reduce the aggregate position from $Q=\sum_i q_i$ to a target $\Ehat\in(0,Q)$. The residual $r_i$ is the position retained by account $i$ after deleveraging. An allocation is a vector representing the residuals of all accounts. An allocation $r\in\R^N$ is feasible if
\begin{equation}
0 \le r_i \le q_i \quad \text{for all } i \in N, \qquad \sum_{i \in N} r_i = \Ehat.
\label{eq:feasible}
\end{equation}
We denote the feasible set of allocations by $\mathcal{F}(q,\Ehat)$. The fraction cut from position $i$ is $h_i=1-r_i/q_i$. Given a target $\Ehat$, the position-weighted mean cut $\bar h=Q^{-1}\sum_i q_i h_i=1-\Ehat/Q$ is fixed.

We make the following assumptions.

\begin{assumption}[Single asset, isolated margin]
\label{as:single}
The batches are processed independently. Moreover, equity $e_i$ assigned to a position is available only to cover losses on that position.
\end{assumption}
For accounts that have positions in multiple markets, we allocate their equity in proportion to the notional of their positions in each market \citep{schlegel2026path}. This division rules out using the profits in one market after the batch to offset losses in another.

\begin{assumption}[Short positions, passive holding]
\label{as:short}
Only the short positions are deleveraged. The residual positions are unchanged over the evaluation horizon $\Delta$.
\end{assumption}
We therefore ignore trading, liquidation, and funding payments during this time horizon.

\begin{assumption}[Finite price scenarios]
\label{as:scen}
The peak mark price over the time horizon $\Delta$, $p^\star=\max_{t\in[\tau,\tau+\Delta]}p_t$, takes values $p_1, \ldots, p_S$ with probabilities $\pi_1, \ldots, \pi_S$, where $p_s \ge p_\tau$, $\pi_s > 0$, and $\sum_s \pi_s = 1$.
\end{assumption}
The reason we consider the peak as opposed to the closing price at the horizon is that the former gives the maximum uncovered loss to the exchange in the absence of any further intervention.

\subsection{Loss, risk, and burden}
\label{sec:loss}

\textbf{Uncovered loss.} At a future price $p$, the loss faced by the exchange due to an account is $L_i(r_i,p)=[(p-p_\tau)r_i-e_i]_+$, where $[x]_+=\max\{x,0\}$. The total uncovered loss is therefore
\begin{equation}
L(r,p)=\sum_{i\in N}L_i(r_i,p).
\label{eq:loss}
\end{equation}
For a given $p$, each term in $L(r,p)$ is the maximum of two affine functions of $r_i$. Therefore, $L(r,p)$ is convex and piecewise linear in $r$.

\textbf{Risk.} The future price $p$ is unknown at the time of deleveraging. So, the risk is a measure of the uncovered loss across future price scenarios. More specifically, we measure the risk $\rho(r)$ by the conditional value at risk (CVaR) of the aggregate uncovered loss. This is the average loss over the worst $1-\beta$ fraction of the probability distribution. For $\beta\in[0,1)$, we use the Rockafellar--Uryasev representation \citep{rockafellar2000cvar}, which extends to discrete losses \citep[Theorem~10]{rockafellar2002general}
\begin{equation}
\rho(r) = \cvar_\beta\big(L(r, p^\star)\big) = \min_{c \in \R} \left\{ c + \frac{1}{1 - \beta} \sum_{s=1}^{S} \pi_s \big[L(r, p_s) - c\big]_+ \right\}.
\label{eq:cvar}
\end{equation}
At $\beta=0$, taking $c=0$ gives the mean loss. With a single price scenario $p$, $\rho(r)$ is the uncovered loss at $p$.

\begin{lemma}[Separability of CVaR]
\label{lem:sep}
Under Assumptions~\ref{as:single} to~\ref{as:scen}, the CVaR of the aggregate uncovered loss equals the sum of the CVaRs of the individual account losses. More specifically,
\begin{equation}
\rho(r)=\sum_{i\in N}\cvar_\beta\big(L_i(r_i,p^\star)\big)
=\sum_{i\in N}\underbrace{\sum_{s=1}^S w_s L_i(r_i,p_s)}_{\displaystyle\phi_i(r_i)},
\label{eq:cvarsep}
\end{equation}
where the weights $w_s$ depend only on the distribution of peak prices and the confidence level $\beta$.
\end{lemma}

\begin{proof}
Without loss of generality, let $p_1\geq\cdots\geq p_S$. Both the individual account's loss and the sum of all losses are nondecreasing in the price. We can therefore use the same upper $1-\beta$ fraction of the price distribution for computing the CVaR of each account's loss and that of the aggregate loss. Let
\begin{equation*}
w_s = \frac{1}{1 - \beta} \min\left\{ \pi_s,\; \Big[1 - \beta - \sum_{j < s} \pi_j\Big]_+ \right\}
\end{equation*}
denote the normalized weight of scenario $s$ in this tail. Changing the order of summation gives
\begin{equation*}
\rho(r) = \sum_s w_s \sum_i L_i(r_i, p_s) = \sum_i \sum_s w_s\, L_i(r_i, p_s) = \sum_i \cvar_\beta\big(L_i(r_i, p^\star)\big). \qedhere
\end{equation*}
\end{proof}
In \eqref{eq:cvarsep}, $\rho(r)$ is a nonnegative weighted sum of convex functions. Therefore, the risk is a convex function of the residuals. As an example, with 300 equally likely scenarios and $\beta=0.95$, only the 15 largest peak prices are used in the optimization irrespective of the allocation.

\textbf{Burden.} Following \citet{schlegel2026path}, we measure the dispersion of cuts by their position-weighted variance. Multiplying this variance by the total position $Q$ gives
\begin{equation}
\begin{aligned}
D(r)&=\sum_{i\in N}q_i(h_i-\bar h)^2\\
&=\sum_{i\in N}q_i\left(\frac{r_i}{q_i}-\frac{\Ehat}{Q}\right)^2\\
&=\sum_{i\in N}\frac{r_i^2}{q_i}-\frac{\Ehat^2}{Q}.
\end{aligned}
\label{eq:burden}
\end{equation}
The last equality follows from $\sum_i r_i=\Ehat$. Thus $D$ is strictly convex on the feasible set and has a unique minimizer. This optimum is the proportional division $r^{\mathrm{prop}}=(\Ehat/Q)q$, where each position is reduced by the same fraction $1-\Ehat/Q$.

We also report the position-weighted Gini coefficient of the cuts,
\begin{equation}
G(r)=\frac{\sum_{i\in N}\sum_{j\in N}q_iq_j|h_i-h_j|}{2Q\sum_{i\in N}q_ih_i}.
\label{eq:gini}
\end{equation}
Let $H$ and $H'$ be two independent draws from the position-weighted distribution of cuts. Then $G=\mathbb{E}|H-H'|/(2\bar h)$. Since $|x-y|\leq x+y-2xy$ for $x,y\in[0,1]$, we have $G\leq 1-\bar h=\Ehat/Q$. Equality holds if and only if every position is either fully closed or fully retained.

We minimize $D$ and examine empirically whether $G$ also falls. We average the burden statistics across markets using initial dollar notional as weights.

\subsection{The optimization problem and the allocation rule}
\label{sec:program}

Given a risk bound $\Rbar$, we solve
\begin{equation}
\mathrm{P}(\Rbar):\qquad \min_{r\in\mathcal{F}(q,\Ehat)} D(r) \quad\text{subject to}\quad \rho(r)\leq\Rbar.
\label{eq:P}
\end{equation}
The feasible set is convex and $D$ is strictly convex. Since the feasible set is closed and bounded, Problem~\eqref{eq:P} has a unique solution whenever it is feasible.

The water-filling rule assigns $r_i^{\mathrm{WF}}=\min\{q_i,\lambda e_i/p_\tau\}$, where $\lambda$ is chosen to meet the target. This allocation rule minimizes the uncovered loss at every price and hence minimizes CVaR \citep{campbell2026risk,schlegel2026path}. The proportional division rule minimizes the variance of cuts. Let
\begin{equation}
R^{\min}=\rho(r^{\mathrm{WF}}),\qquad R^{\mathrm{prop}}=\rho(r^{\mathrm{prop}})
\label{eq:endpoints}
\end{equation}
be the risks associated with these two rules. Problem~\eqref{eq:P} is feasible if and only if $\Rbar\geq R^{\min}$. For $\Rbar\geq R^{\mathrm{prop}}$, proportional division is optimal. We call $\rho(r)-R^{\min}$ the excess risk of $r$.

\textbf{The allocation rule.} Instead of specifying a fixed dollar bound in \eqref{eq:P}, which may be infeasible in one market and allow proportional division in another, we specify the fraction $\kappa\in[0,1]$ of the excess risk of proportional division that the exchange is willing to bear. Setting $R_\kappa=R^{\min}+\kappa(R^{\mathrm{prop}}-R^{\min})$ gives
\begin{equation}
r^\kappa(q,e,\Ehat)=\underset{\substack{r\in\mathcal{F}(q,\Ehat)\\ \rho(r)\leq R_\kappa}}{\operatorname{arg\,min}}\; D(r).
\label{eq:kappa}
\end{equation}
For ease of notation, we suppress the dependence of the rule on the mark price, the distribution of future prices, and the confidence level $\beta$.

\citet[Theorem~2.16]{campbell2026risk} show that a continuum of allocations may minimize CVaR. At $\kappa=0$, our rule selects the one with the smallest variance of cuts. The $\theta$-family of \citet{schlegel2026path} selects water-filling at its minimum-risk endpoint. At $\kappa=1$, our rule returns proportional division. When both risk bounds coincide, it returns proportional division for every $\kappa$.

\textbf{Properties.} Accounts with identical positions and equities receive identical residuals. Suppose this is not the case. We can exchange the residuals of these two accounts without changing the risk or the variance of the cuts. We would then have two different solutions to \eqref{eq:kappa}, contradicting the uniqueness of the solution. Now suppose we multiply the positions, equities, and the target by a factor $t>0$. Both the objective function and the risk bound are multiplied by the same factor as is the risk associated with each allocation. So, the residuals are also multiplied by $t$.

An account can split its position and equity across two accounts in the same proportion. Does this change the total position retained by the trader? Let $x$ be the sum of the residuals of the two accounts after the split. Consider dividing $x$ between the two accounts in the same proportion as the initial positions. The total amount cut remains the same. Also, the uncovered loss at any price cannot increase by doing this, since $[u+v]_+\leq[u]_++[v]_+$. The variance of the cuts decreases unless both accounts were already cut by the same percentage. Under both water-filling and proportional division, the two accounts together retain exactly what the original account would have retained. So, the risk bound $R_\kappa$ remains the same after the split. With equal percentage cuts on the two accounts, we are back to the original problem.

Section~\ref{sec:programs} examines consistency and splits that change leverage.

%% file: sec_programs.tex
\section{Two allocation rules as optimization problems}
\label{sec:programs}

In Section~\ref{sec:model}, we formulated the problem of deleveraging as a minimization of the variance of the cuts subject to a risk bound (Equation~\ref{eq:P}). In this section, we explore whether the rules of \citet{schlegel2026path} can be framed as solutions to a similar convex optimization problem. What is the objective function that these rules minimize?

Let $\hat{\ell}_i=p_\tau r_i/e_i=\ell_i(1-h_i)$ denote the leverage of account $i$ after deleveraging.

\subsection{The axiomatic family}
\label{sec:separable}

\textbf{Consistency.} A rule is consistent if applying it to a subset of accounts with the total amount originally allocated to them leaves their individual allocations unchanged.

\citet{young1987dividing} studied the problem of dividing a given amount among individuals with different claims on this amount. Let $q_i$ be the claim of individual $i$ and $r_i$ be the amount allocated to this individual. An allocation rule is symmetric if individuals with identical claims receive identical amounts. \citet[Theorem~1]{young1987dividing} showed that a continuous and symmetric allocation rule is consistent if and only if it admits a parametric representation $r_i=f(q_i,\lambda)$. The function $f$ is continuous and nondecreasing in $\lambda$. As $\lambda$ varies from 0 to 1, the amount allocated to individual $i$ varies from 0 to $q_i$. The value of $\lambda$ is the same for all individuals and is set such that the sum of the individual allocations equals the given amount.

The proof of Theorem~2 in \citet{young1987dividing} shows how we can derive an objective function for which the allocation given by $f$ is the minimizer. Let $f^{-1}(q,t)$ denote the smallest value of $\lambda$ for which an individual with a claim $q$ receives an amount $t$. The penalty associated with an allocation $r$ is
\begin{equation}
H(q,r)=\int_0^r f^{-1}(q,t)\,dt.
\label{eq:young}
\end{equation}
The allocation rule minimizes $\sum_i H(q_i,r_i)$ subject to the constraints in \eqref{eq:feasible}. To see why this is the case, consider a strictly increasing function $f$. At an interior optimum, the marginal penalties of all the individuals must be the same. Otherwise, we can reduce the total penalty by transferring a small amount from an individual with a higher marginal penalty to one with a lower marginal penalty. Let $\lambda$ be this common marginal penalty. From \eqref{eq:young}, we have $f^{-1}(q_i,r_i)=\lambda$, or equivalently, $r_i=f(q_i,\lambda)$.

\textbf{The allocation function for deleveraging.} In the deleveraging problem, an account is characterized by two quantities, its initial position $q_i$ and its equity $e_i$. \citet[Theorem~1]{kaminski2006parametric} extended Young's representation to problems where individuals can be characterized by more than their claims. Using this result, \citet[Theorem~2.2]{schlegel2026path} characterize the allocation functions that also satisfy path independence. For finite values of the parameter $b$, the position retained by an account with an initial position $q$ and equity $e$ is given by
\begin{equation}
F_\lambda(q,e)=\varphi_b^{-1}\big(\lambda\varphi_b(q)\big), \qquad \varphi_b(x)=\frac{\exp(bx)-1}{b},
\label{eq:schedule}
\end{equation}
where $\varphi_0(x)=x$ by continuity. Now suppose we multiply the positions, equities, and the target by the same factor. Requiring that the percentage cuts remain unchanged gives $b=\theta p_\tau/e$ \citep[Proposition~2.3]{schlegel2026path}. Substituting for $b$ in \eqref{eq:schedule} and writing the equation in terms of the leverage before and after deleveraging gives
\begin{equation}
\varphi_\theta(\hat{\ell}_i)=\lambda\varphi_\theta(\ell_i),\qquad
\varphi_\theta(x)=
\begin{cases}
\dfrac{\exp(\theta x)-1}{\theta}, & \theta\neq0,\\[8pt]
x, & \theta=0.
\end{cases}
\label{eq:clearing}
\end{equation}
Thus, if we apply the transformation $\varphi_\theta$ to the leverage of each account, every account retains the same fraction $\lambda$ of its initial transformed leverage. We denote the resulting allocation by $r^\theta(q,e,\Ehat)$.

\textbf{The penalty for an account.} To obtain the penalty in \eqref{eq:young}, we first need to find the value of $\lambda$ at which an account with position $q$ and equity $e$ retains a position $r$. From \eqref{eq:clearing}, this is $\varphi_\theta(p_\tau r/e)/\varphi_\theta(\ell)$. Substituting this expression in \eqref{eq:young} and making the change of variable $x=p_\tau t/e$, we get $H((q,e),r)=(e/p_\tau)\Psi_\theta(\hat{\ell};\ell)$, where
\begin{equation}
\begin{aligned}
\Psi_\theta(x;\ell)
&=\frac{1}{\varphi_\theta(\ell)}\int_0^x\varphi_\theta(t)\,dt\\[4pt]
&=
\begin{cases}
\dfrac{\exp(\theta x)-1-\theta x}{\theta^2\varphi_\theta(\ell)}, & \theta\neq0,\\[10pt]
\dfrac{x^2}{2\ell}, & \theta=0.
\end{cases}
\end{aligned}
\label{eq:psi}
\end{equation}
Here $\ell$ is the initial leverage of the account and $x\in[0,\ell]$ is a possible value of its leverage after deleveraging.

\begin{proposition}[A separable objective for the $\theta$-family]
\label{prop:separable}
For every finite $\theta\in\R$ and $0<\Ehat<Q$, the allocation $r^\theta(q,e,\Ehat)$ is the unique solution of
\begin{equation}
\mathrm{A}(\theta):\qquad \min_{r\in\mathcal{F}(q,\Ehat)} \sum_{i\in N}\frac{e_i}{p_\tau}\Psi_\theta\left(\frac{p_\tau r_i}{e_i};\ell_i\right).
\label{eq:A}
\end{equation}
\end{proposition}

\begin{proof}
Differentiating the penalty assigned to account $i$ with respect to its residual $r_i$ gives
\begin{equation*}
\frac{\partial H((q_i,e_i),r_i)}{\partial r_i}=\frac{\varphi_\theta(\hat{\ell}_i)}{\varphi_\theta(\ell_i)}.
\end{equation*}
Since $\varphi_\theta'(x)=\exp(\theta x)>0$, the marginal penalty increases strictly with $r_i$. So, the objective function in \eqref{eq:A} is strictly convex.

Now consider increasing $\lambda$ from 0 to 1 in \eqref{eq:clearing}. The residual of each account increases continuously and strictly from 0 to its initial position $q_i$. Therefore, the sum of the residuals increases from 0 to $Q$. Since $0<\Ehat<Q$, there is a unique value of $\lambda\in(0,1)$ for which the sum of the residuals is $\Ehat$. At this value of $\lambda$, every account retains a positive amount less than its initial position and the marginal penalty of every account is $\lambda$. These are precisely the first-order optimality conditions for \eqref{eq:A}. The uniqueness of the solution follows from the strict convexity of the objective function.
\end{proof}

\textbf{What does $\theta$ control?} Consider a negative value of $\theta$. For accounts with leverage small compared to $1/|\theta|$, we can approximate $\varphi_\theta(x)$ by $x$. From \eqref{eq:clearing}, we get $\hat{\ell}_i\approx\lambda\ell_i$. So, all these accounts are cut by approximately the same percentage.

Now consider accounts with very high leverage. As the leverage increases, $\varphi_\theta(\ell_i)$ approaches $1/|\theta|$. Substituting this value in \eqref{eq:clearing}, we find that the leverage after deleveraging approaches $-\log(1-\lambda)/|\theta|$. This quantity is the same for all the accounts. Thus, the same rule that cuts positions of low leverage by approximately the same percentage brings down positions of high leverage to approximately the same leverage. For $\theta=-1$, the change in the behavior of the rule occurs around a leverage of 1.

At $\theta=0$, the optimization problem in \eqref{eq:A} reduces to minimizing $\sum_i r_i^2/q_i$. From Equation~\eqref{eq:burden}, this gives proportional division. As $\theta$ tends to $-\infty$, the allocation approaches water-filling, which minimizes $\sum_i e_i\hat{\ell}_i^2$ over the same feasible set.

An observation we make from \eqref{eq:psi} is that once $\theta$ is fixed, the penalty for retaining a given amount of a position is the same whether the exchange wishes to protect itself against a 2 percent or a 50 percent increase in the price of the asset.

\subsection{Minimizing the variance of cuts subject to a risk bound}
\label{sec:coupled}

We now write our optimization problem in a form similar to \eqref{eq:A}. Since the target fixes the mean percentage cut, minimizing the variance of the cuts is equivalent to minimizing $\sum_i q_i h_i^2$. Also, from Lemma~\ref{lem:sep}, the risk to the exchange is the sum of the risks associated with the individual accounts. Using these two observations, we can write \eqref{eq:P} as
\begin{equation}
\mathrm{B}(\Rbar):\qquad \min_{r\in\mathcal{F}(q,\Ehat)} \sum_{i\in N}q_i h_i^2 \quad\text{subject to}\quad \sum_{i\in N}\phi_i(r_i)\leq\Rbar.
\label{eq:B}
\end{equation}
Suppose we remove the constraint on the risk in \eqref{eq:B}. The resulting allocation is simply proportional division. Now let $\eta\geq0$ be the Lagrange multiplier associated with this constraint. For a fixed value of $\eta$, the Lagrangian minimization problem is
\begin{equation*}
\min_{r\in\mathcal{F}(q,\Ehat)} \sum_{i\in N}\left[q_i h_i^2+\eta\phi_i(r_i)\right].
\end{equation*}
We again have a sum of penalties, one per account, with the constraint on the total position retained being the only constraint relating the accounts. What then is the difference between the two formulations?

Consider adding an account to a batch. For a fixed value of $\theta$ in \eqref{eq:A}, the penalty function associated with each of the existing accounts remains the same. The value of $\lambda$ required to meet the target may change. In \eqref{eq:B}, the value of $\eta$ required to meet the risk bound can also change with the addition of an account. So, even if the position and equity of an existing account remain unchanged, the penalty associated with retaining a given amount of its position can change.

\subsection{The allocation under a single price rebound}
\label{sec:single}

Suppose we know that the price of the asset will go up from $p_\tau$ to $p>p_\tau$. How much of a short position can an account with equity $e_i$ retain without incurring a loss greater than its equity? Since the loss per unit of the asset is $p-p_\tau$, this amount is $b_i=e_i/(p-p_\tau)$. For every additional unit retained by the account, the exchange incurs a loss of $p-p_\tau$ dollars. On the other hand, reducing the position below $b_i$ does not reduce the loss to the exchange any further.

\begin{proposition}[Optimal allocation under a single price rebound]
\label{prop:closed}
Suppose $S=1$, $p>p_\tau$, and $0<\Ehat<Q$. For every feasible risk bound $\Rbar$, there exist two common cut levels $0\leq h_{\mathrm{lo}}\leq h_{\mathrm{hi}}\leq1$ such that the unique solution of \eqref{eq:B} is
\begin{equation}
r_i=\operatorname{median}\left\{(1-h_{\mathrm{lo}})q_i,\; b_i,\; (1-h_{\mathrm{hi}})q_i\right\}.
\label{eq:closed}
\end{equation}
If the risk constraint is slack, the two cut levels can be chosen equal and the allocation is proportional. If $\Rbar=R^{\min}=0$, the allocation reduces to
\begin{equation}
r_i=\min\left\{(1-h_{\mathrm{lo}})q_i,\; \frac{e_i}{p-p_\tau}\right\}.
\label{eq:minform}
\end{equation}
\end{proposition}

\begin{proof}
Let $d=p-p_\tau$. For a single price scenario, the risk constraint is $d\sum_i[r_i-b_i]_+\leq\Rbar$. Since the feasible set is polyhedral and the objective function is convex, the KKT conditions are necessary and sufficient for optimality. Because every constraint is affine, no constraint qualification is required, so Lagrange multipliers exist even when $\Rbar=R^{\min}$ and the risk constraint has no strictly feasible point.

Let $\eta\geq0$ and $\mu$ be the Lagrange multipliers associated with the risk constraint and the target, respectively. For each account $i$, the optimal residual minimizes
\begin{equation*}
\frac{(q_i-r_i)^2}{q_i}+\eta d[r_i-b_i]_+-\mu r_i
\end{equation*}
over $0\leq r_i\leq q_i$. The first-order conditions below and above $b_i$ give, respectively,
\begin{equation*}
h_{\mathrm{lo}}=-\frac{\mu}{2},\qquad h_{\mathrm{hi}}=-\frac{\mu}{2}+\frac{\eta d}{2},
\end{equation*}
where both cut levels are truncated to $[0,1]$. Since $\eta\geq0$, $h_{\mathrm{lo}}\leq h_{\mathrm{hi}}$. If $b_i$ lies between the two corresponding residuals, the minimum occurs at $b_i$. This gives \eqref{eq:closed}.

When the risk constraint is slack, complementary slackness gives $\eta=0$ and both cut levels coincide. When $\Rbar=0$, the risk constraint reduces to $r_i\leq b_i$ for every account, giving \eqref{eq:minform}.
\end{proof}

\textbf{Computing the cut levels.} Suppose the constraint on the risk is binding. Of the $\Ehat$ units retained by all the accounts, how many are covered by their equity? Since each unit in excess of what the equity covers costs the exchange $d$ dollars, there are $\Rbar/d$ such units. The remaining $\Ehat-\Rbar/d$ units are covered by the equity of the accounts.

From \eqref{eq:closed}, the amount covered by the equity of account $i$ is $\min\{(1-h_{\mathrm{lo}})q_i,b_i\}$. The amount in excess of what its equity covers is $[(1-h_{\mathrm{hi}})q_i-b_i]_+$. Summing these quantities over all the accounts gives
\begin{equation}
\sum_i\min\{(1-h_{\mathrm{lo}})q_i,b_i\}=\Ehat-\frac{\Rbar}{d}
\label{eq:hlo}
\end{equation}
and
\begin{equation}
\sum_i\big[(1-h_{\mathrm{hi}})q_i-b_i\big]_+=\frac{\Rbar}{d}.
\label{eq:hhi}
\end{equation}
We can therefore compute the two cut levels separately. Each of the above equations has only one unknown and the left-hand side is a continuous nonincreasing function of this unknown. Both equations can be solved by bisection. If an equation admits an interval of solutions, we choose the solutions such that $h_{\mathrm{lo}}\leq h_{\mathrm{hi}}$.

\textbf{Comparison with water-filling.} Both water-filling and the allocation in \eqref{eq:minform} impose an upper bound on the leverage of an account after deleveraging. In water-filling, the amount to be cut determines this upper bound. An account whose leverage is below this bound is left untouched. In \eqref{eq:minform}, the price rebound determines the upper bound on leverage, $p_\tau/(p-p_\tau)$. The amount to be cut determines the common percentage cut.

Consider again a 10 percent increase in the price of the asset. The upper bound on leverage in \eqref{eq:minform} is 10. Suppose water-filling brings down the leverage of an account from 8 to 6. As far as this price increase is concerned, the equity of the account was sufficient to cover the loss even at a leverage of 8. We can therefore distribute some of this cut across the other accounts without increasing the risk to the exchange.

In Section~\ref{sec:model}, we saw that splitting the position and equity of an account in the same proportion does not benefit the trader. What happens if the trader splits them in different proportions? One of the resulting accounts will have a higher leverage and the other a lower leverage than the original account. We show that when the minimum risk is zero, the trader cannot benefit from such a split either. In the following, $r^0$ denotes the allocation given by \eqref{eq:kappa} at $\kappa=0$.

\begin{corollary}[Split-proofness at zero risk]
\label{cor:split}
Under Assumptions~\ref{as:single} to~\ref{as:scen}, suppose that $R^{\min}=0$. Then the allocation $r^0$ is split-proof.
\end{corollary}

\begin{proof}
Let $d=\max_s(p_s-p_\tau)$ be the largest price increase among the given scenarios. If $d=0$, the allocation is proportional and the result follows. Now suppose $d>0$. Since the loss of each account is nondecreasing in the price and the highest price has a positive weight in the computation of CVaR, the risk is zero if and only if the uncovered loss at the highest price is zero.

Let $c_i=\min\{q_i,e_i/d\}$ be the maximum position that account $i$ can retain without incurring an uncovered loss at this price. From \eqref{eq:minform}, the position retained by account $i$ is $r_i=\min\{\alpha q_i,c_i\}$, where $\alpha$ is the common fraction retained before applying the cap. The value of $\alpha$ is chosen to meet the target.

Suppose account $i$ splits into a set of accounts $J$ such that $\sum_{j\in J}q_j=q_i$ and $\sum_{j\in J}e_j=e_i$. There are two cases to consider.

\emph{Case 1. Zero risk is feasible after the split.} Suppose we use the same value of $\alpha$ as before the split. The total position retained by the accounts in $J$ is
\begin{equation*}
\begin{aligned}
\sum_{j\in J}\min\{\alpha q_j,c_j\}
&\leq\min\left\{\alpha\sum_{j\in J}q_j,\ \frac{1}{d}\sum_{j\in J}e_j\right\}\\
&=\min\{\alpha q_i,e_i/d\}=r_i.
\end{aligned}
\end{equation*}
So, at the original value of $\alpha$, the total position retained by all the accounts after the split is at most $\Ehat$. To meet the target, we can either keep $\alpha$ unchanged or increase it. In either case, every account other than the ones involved in the split retains at least as much as it did before the split.

\emph{Case 2. Zero risk is infeasible after the split.} In this case, the sum of the $c_i$'s over all the accounts after the split is less than the target $\Ehat$. We first show that in any allocation that minimizes risk, each account must retain at least $c_i$.

Suppose an account retains less than $c_i$. Since the target exceeds the sum of the $c_i$'s, there must be another account that retains more than what its equity covers at the highest price. Transfer a small amount of the position from the second account to the first. This reduces the uncovered loss at the highest price. At every other price, the first account still has enough equity to cover its loss and the loss of the second account cannot increase. By Lemma~\ref{lem:sep}, this reduces the risk to the exchange, contradicting the optimality of the allocation.

So, every account $k$ other than the ones involved in the split retains at least $c_k$ after the split. Before the split, it retained at most $c_k$.

In both cases, none of the other accounts retain less than what they did before the split. Since the total position to be retained is the same before and after the split, the accounts in $J$ can together retain at most $r_i$.
\end{proof}

\subsection{Consistency and the choice of the risk bound}
\label{sec:consistency}

In Corollary~\ref{cor:split}, we required that the minimum risk be zero. For consistency, we can relax this requirement. Even when the minimum risk is positive, the allocation that minimizes the variance of cuts among all the risk minimizers is consistent.

\begin{proposition}[Consistency at minimum risk]
\label{prop:consistent}
Under Assumptions~\ref{as:single} to~\ref{as:scen}, the allocation rule $r^0$ is consistent for any fixed distribution of peak prices and confidence level $\beta$.
\end{proposition}

\begin{proof}
Consider a nonempty subset of accounts $M\subseteq N$. Let $\Ehat_M=\sum_{i\in M}r_i^0$ be the total position retained by these accounts in the original allocation. We now solve the deleveraging problem for the accounts in $M$ alone with $\Ehat_M$ as the target. If $\Ehat_M$ is zero or is equal to the sum of the initial positions of the accounts in $M$, there is only one feasible allocation and the result follows.

Can we obtain a lower risk for the accounts in $M$ by redistributing $\Ehat_M$ among them? Suppose we can. Replace the residuals of the accounts in $M$ in the original allocation by these new residuals and leave all the other residuals unchanged. The total position retained is still $\Ehat$. By Lemma~\ref{lem:sep}, the risk to the exchange is the sum of the individual account risks. So, we have obtained an allocation with a lower risk than $r^0$, which is a contradiction.

Now suppose we can achieve the same minimum risk for the accounts in $M$ with a smaller variance of cuts. Since the target for these accounts is fixed, from \eqref{eq:burden}, the new allocation must have a smaller value of $\sum_{i\in M}r_i^2/q_i$. Again, replace the residuals of the accounts in $M$ in the original allocation by the new residuals. The risk to the exchange remains the same but the variance of the cuts across all the accounts decreases. This contradicts the choice of $r^0$ as the allocation with the smallest variance among all the risk minimizers. The result follows from the uniqueness of the solution to \eqref{eq:kappa}.
\end{proof}

At the other extreme, when $\kappa=1$, every position is cut by the same percentage and the rule is consistent. What happens for intermediate values of $\kappa$? When we restrict the problem to a subset of accounts, we recompute both the minimum risk and the risk under proportional division for this subset. Even if we use the same value of $\kappa$, the resulting risk bound for the subset can be different from the risk associated with these accounts in the original allocation.

\citet[Proposition~6.3]{schlegel2026path} propose using historical deleveraging problems to choose a value of $\theta$. They choose the largest $\theta$ among the split-proof rules that satisfies the risk bound on every problem used for calibration, provided such a value exists. In our formulation, the exchange specifies the risk bound for the batch being deleveraged. In Section~\ref{sec:frontier}, we compare the two formulations at the same level of risk. In Section~\ref{sec:axioms}, we examine consistency, path independence, and the incentives for traders to split or merge their accounts.

%% file: sec_data.tex
\section{Data and reconstruction}
\label{sec:data}

Hyperliquid's deleveraging fills tell us which positions the exchange cut and by how much. To apply the rules in Section~\ref{sec:programs}, we also need the short positions it left untouched. We reconstruct both sets of positions immediately before each selected batch on 10 October 2025.

\subsection{Reconstructing the population of short positions}
\label{sec:reconstruction}

\textbf{Data sources.} We obtained the account and transaction data from the HyperReplay and HyperMultiAssetedADL repositories of ConejoCapital \citep{conejo2025replay, conejo2025adl}.\footnote{HyperReplay is distributed under a non-commercial license with an attribution requirement. Powered by HyperReplay, \copyright\ ConejoCapital.} The data include a snapshot of the accounts at block 758{,}750{,}000 (20:04:54 UTC), trades and ledger movements from 20:00 to 22:00 UTC, one-minute Hyperliquid mark prices for 10 October, and 34{,}983 deleveraging fills.

\textbf{Markets and batches.} All the deleveraging fills in a market with the same block timestamp form a batch. Following \citet[Section~7.1]{schlegel2026path}, we select the first batch that accounts for at least 1 percent of the total notional deleveraged in that market. The amount to be cut is the same for all the rules and equals the amount Hyperliquid cut in this batch.

We select the 18 largest markets by notional deleveraged for which one-minute prices are available. MNT ranks eighteenth but lacks the required price history. We use IP in its place. The markets are BTC, ETH, SOL, HYPE, XPL, PUMP, ENA, AVAX, FARTCOIN, XRP, ASTER, LINK, LTC, ZEC, DOGE, SUI, PENGU, and IP. The batches occurred between 21:16:04 and 21:17:06 UTC.

\textbf{Account balances and positions.} To obtain the cash balance of each account, we subtract the unrealized profit or loss on all open positions from the account value at the snapshot, using the snapshot marks. We update positions, entry prices, and cash balances using trades and ledger movements after the snapshot block and strictly before the batch timestamp.

Immediately before the batch, the equity of account $i$ is
\begin{equation}
V_i(\tau) = C_i(\tau) + \sum_m U_{im}(\tau),
\label{eq:equity}
\end{equation}
where $C_i$ is the cash balance and $U_{im}$ is the unrealized profit or loss in market $m$. We compute $U_{im}$ by multiplying the signed position $q_{im}$ by the difference between the mark $p_{m,\tau}$ and the entry price. For the market being deleveraged, we use the volume-weighted execution price of the batch. For the other markets, we linearly interpolate the one-minute Hyperliquid marks to the batch time.

How much of this equity is available to cover losses on a given position? We allocate equity in proportion to marked notional as described in Section~\ref{sec:prim}. For market $m$, this gives
\begin{equation}
e_{im} = V_i(\tau)\, \frac{p_{m,\tau}\, |q_{im}|}{\sum_k p_{k,\tau}\, |q_{ik}|}.
\label{eq:ealloc}
\end{equation}
This gives all positions in an account the same leverage. We apply \eqref{eq:ealloc} to both isolated and cross margin and use the recorded margin mode for the audit in Section~\ref{sec:audit}.

\textbf{Sample construction.} Following \citet{schlegel2026path}, we exclude accounts absent from the snapshot and positions with nonpositive equity. We also exclude positions whose leverage exceeds twice the highest leverage setting observed in the snapshot for that market. Subtracting the amount cut from each short position in the batch and summing the residuals gives the target $\Ehat$ for the market.

We reconstructed 39{,}482 short positions worth \$5.233 billion, including a position for every account deleveraged in the selected batches. Hyperliquid closed \$543.9 million, or 10.39 percent of the total. The alternative rules can cut any short position in the sample. Of these, 2{,}292 positions accounting for 13.51 percent of initial notional had zero or negative unrealized profit at the batch price. Hyperliquid cut none of them.

\subsection{Validation against the published replay}
\label{sec:validation}

\citet{schlegel2026path} report 39{,}915 positions worth \$5.219 billion, of which 10.24 percent was deleveraged. They report batches between 21:16 and 21:19 UTC and reconstruct marks at three-second intervals. We cannot isolate the contribution of either difference to the discrepancy in the estimates.

We compare our results with those in their Table~1 for the actual cuts on Hyperliquid, water-filling, proportional division, and the five rules with $\theta\in\{-3,-1.25,-1,-0.5,-0.3\}$. In addition to the Gini coefficient, we compute the position-weighted mean absolute deviation of the cuts,
\begin{equation}
\mathrm{MAD}(r) = \frac{1}{Q} \sum_i q_i\, |h_i - \bar{h}|.
\label{eq:mad}
\end{equation}
We sort positions by decreasing percentage cut and compute the share of the reduction borne by the first 10 percent of initial notional. We include only the fraction of the last position needed to reach 10 percent. We weight each market by its initial notional when averaging the three measures.

For Hyperliquid, we obtain a Gini coefficient of 0.833 compared to 0.834 in the published replay. For $\theta=-1$, the corresponding values are 0.380 and 0.386. The largest absolute difference across the eight allocations is 0.008. Both studies rank the allocations in the same order on each of the three measures.

\subsection{Price scenarios}
\label{sec:scenarios}

We use a 24-hour horizon and $\beta=0.95$. Of the three sets of scenarios, only the one based on the preceding month could have been constructed at the time of the batch. Appendix~\ref{app:replication} gives the replication details.

\textbf{Realized price path.} We take the highest price over the 24 hours starting at the batch, including the batch price. Hyperliquid marks are available only through 23:59 UTC on 10 October. Thereafter, we multiply each Binance minute high by the ratio of the Hyperliquid mark to the Binance close at 23:59 UTC. Nine markets accounting for 87.0 percent of initial notional peaked before the two series were joined.

\textbf{Resampling returns.} Following \citet{schlegel2026path}, we divide one-minute log returns on Binance perpetual futures into four-hour blocks. We use the 30 days preceding each batch and, separately, the seven days following it. For each market and period, we draw six blocks with replacement to construct a 24-hour path starting at the batch price. All rules use the same 300 equally likely paths.

For each market, we compute the mean and the 95th percentile of the ratio of the peak price to the batch price. We average both statistics across markets by initial notional. With returns from the preceding month, the mean is 1.026 and the 95th percentile is 1.073. With returns from the subsequent week, these increase to 1.054 and 1.172, respectively.

\textbf{Fixed price rebounds.} We keep the positions, equities, and the target fixed in each market and solve the problem in Proposition~\ref{prop:closed} separately for price rebounds of 2, 5, 10, 15, 20, 30, and 50 percent.

%% file: sec_frontier.tex
\section{The fairness gap at equal risk}
\label{sec:frontier}

How much more evenly can the exchange cut the positions at the same risk? For each market, we compute the risk of a given $\theta$-rule and use it as the bound $\Rbar$ in \eqref{eq:P}. We call the solution the \emph{matched allocation}. This precludes shifting risk across markets.

For $\theta\leq0$, the risk of the $\theta$-rule is at most that of proportional division \citep[Proposition~5.4]{schlegel2026path}. Suppose the matched allocation had a lower risk than the $\theta$-rule. We could move slightly towards proportional division and reduce the variance of the cuts without exceeding the bound. This contradicts optimality. So, the two allocations have the same risk. Since the $\theta$-rule itself is feasible, the variance cannot increase. There is no such guarantee for the Gini coefficient.

\begin{figure}[!htb]
\centering
\includegraphics[width=\textwidth]{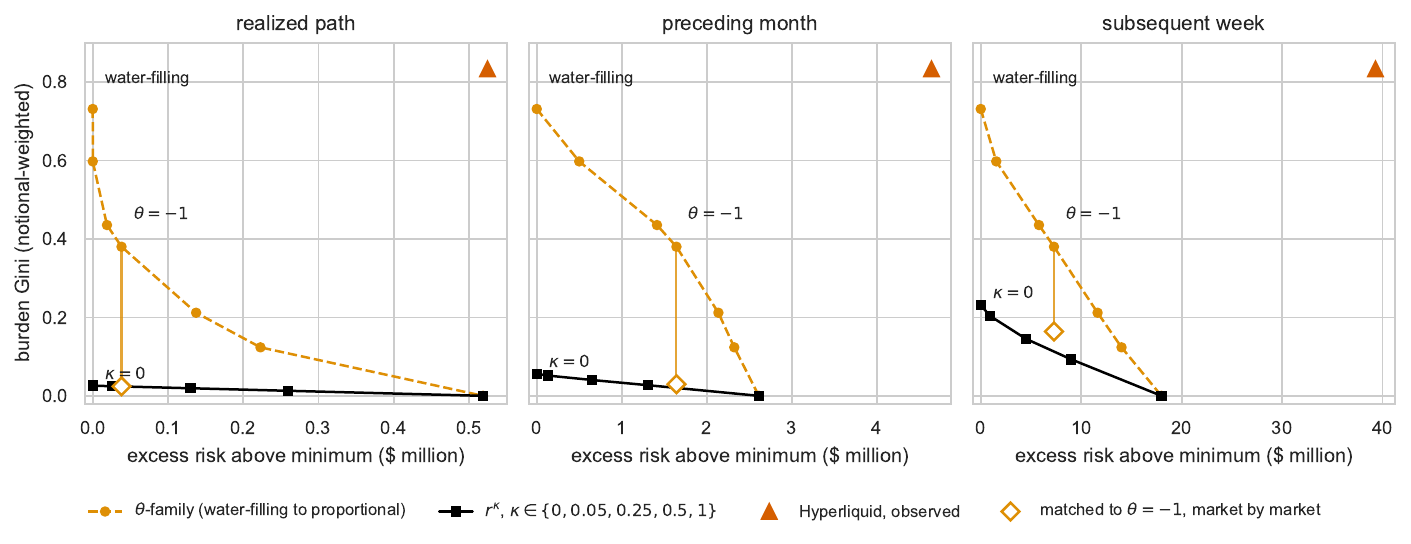}
\caption{Gini coefficient and excess risk over 24 hours. We weight market Ginis by initial notional and sum excess $\cvar_{0.95}$ across markets. The dashed curve starts at water-filling and the solid curve at $\kappa=0$. Both end at proportional division. Each vertical segment joins $\theta=-1$ to the matched allocation (diamond). The triangles give the actual cuts on Hyperliquid.}
\label{fig:frontier}
\end{figure}

Figure~\ref{fig:frontier} shows the Gini coefficient of the cuts against the excess risk. Each point on a curve uses the same $\theta$ or $\kappa$ across markets. The diamonds give the allocations matched to $\theta=-1$, the middle of the five negative values in Section~\ref{sec:validation}. The largest gap is near minimum risk.

Hyperliquid has the highest Gini coefficient in all three panels. On the realized path, its excess risk was about \$6,000 more than that of proportional division. With returns from the subsequent week, the corresponding excess risks were \$39.3 million and \$18.0 million.

\subsection{Matching risk under three price distributions}
\label{sec:frontier:sets}

\textbf{Comparison with the $\theta=-1$ rule.} On the realized path, the loss under this rule exceeds the minimum by about \$38,000 across the 18 markets (Table~\ref{tab:frontier}). Keeping the loss fixed in each market reduces the Gini coefficient from 0.380 to 0.024 and the mean absolute deviation of the cuts from 4.00 to 0.15 percentage points.

With returns from the preceding month, the matched allocation gives a Gini coefficient of 0.030. In both cases, the reduction exceeds 90 percent. Returns from the subsequent week give larger rebounds and expose more short positions to uncovered losses. The Gini coefficient increases to 0.164. Across five bootstrap seeds, it ranges from 0.03 to 0.06 for the preceding month and from 0.12 to 0.23 for the subsequent week.

\textbf{Comparison at minimum risk.} Water-filling gives a Gini coefficient of 0.731 under all three price distributions. Choosing the allocation with the smallest variance among the risk minimizers gives 0.026 on the realized path, 0.056 for the preceding month, and 0.232 for the subsequent week. This choice preserves consistency (Proposition~\ref{prop:consistent}).

\begin{table}[!htb]
\centering
\caption{Dispersion of cuts at equal risk over 24 hours. Each matched row uses the preceding rule's risk in each market as its bound. We weight Gini and MAD by initial market notional. MAD is in percentage points. Excess risk is summed across markets in thousands of dollars. For $\theta=-3$, realized excess loss is \$33.67. Matched risks differ by less than one cent in each market.}
\label{tab:frontier}
\small
\begin{tabular}{lrrrrrrrrr}
\toprule
 & \multicolumn{3}{c}{Realized path} & \multicolumn{3}{c}{Preceding month} & \multicolumn{3}{c}{Subsequent week} \\
\cmidrule(lr){2-4}\cmidrule(lr){5-7}\cmidrule(lr){8-10}
Rule & Gini & MAD & Excess & Gini & MAD & Excess & Gini & MAD & Excess \\
\midrule
Hyperliquid          & 0.833 & 15.59 & 525 & 0.833 & 15.59 & 4,640 & 0.833 & 15.59 & 39,293 \\
Water-filling        & 0.731 & 10.47 &   0 & 0.731 & 10.47 &     0 & 0.731 & 10.47 &      0 \\
$\kappa = 0$         & 0.026 &  0.15 &   0 & 0.056 &  0.39 &     0 & 0.232 &  3.99 &      0 \\
$\theta=-3$          & 0.597 &  7.94 & $<1$ & 0.597 &  7.94 &   499 & 0.597 &  7.94 &  1,544 \\
\quad Matched        & 0.026 &  0.15 & $<1$ & 0.048 &  0.32 &   499 & 0.217 &  3.50 &  1,544 \\
$\theta=-1$          & 0.380 &  4.00 &  38 & 0.380 &  4.00 & 1,642 & 0.380 &  4.00 &  7,290 \\
\quad Matched        & 0.024 &  0.15 &  38 & 0.030 &  0.20 & 1,642 & 0.164 &  2.33 &  7,290 \\
$\theta=-0.5$        & 0.212 &  2.08 & 137 & 0.212 &  2.08 & 2,135 & 0.212 &  2.08 & 11,632 \\
\quad Matched        & 0.020 &  0.13 & 137 & 0.018 &  0.13 & 2,135 & 0.107 &  1.44 & 11,632 \\
$\theta=-0.3$        & 0.124 &  1.23 & 223 & 0.124 &  1.23 & 2,322 & 0.124 &  1.23 & 14,014 \\
\quad Matched        & 0.017 &  0.12 & 223 & 0.012 &  0.10 & 2,322 & 0.062 &  0.84 & 14,014 \\
$\kappa = 0.25$      & 0.019 &  0.11 & 130 & 0.040 &  0.26 &   653 & 0.145 &  2.20 &  4,496 \\
Proportional         & 0.000 &  0.00 & 519 & 0.000 &  0.00 & 2,611 & 0.000 &  0.00 & 17,984 \\
\bottomrule
\end{tabular}
\end{table}

\textbf{Differences across markets.} BTC and ETH account for 63 percent of initial notional. In both markets, $\theta=-1$ attains minimum risk under all three distributions. Matching its risk therefore gives the allocation at $\kappa=0$. The notional-weighted mean Ginis for BTC and ETH are 0.021, 0.008, and 0.106, respectively. In some markets the gains are small. With returns from the preceding month, the Gini falls from 0.207 to 0.205 in XPL and from 0.675 to 0.661 in ZEC.

Using unrounded values, we find a lower Gini for the matched allocation in 50 of 54 comparisons. For the preceding month, the Gini increases from 0.165 to 0.201 in ASTER. For the subsequent week, it increases from 0.714 to 0.903 in DOGE, from 0.562 to 0.700 in XRP, and from 0.170 to 0.179 in HYPE. In all four cases, the variance of the cuts decreases.

\subsection{Why is there so much room to redistribute the cuts?}
\label{sec:why}

Suppose the price of the asset increases by a fraction $\sigma>0$. If account $i$ retains its entire short position, it loses $\sigma p_\tau q_i$ dollars. Its equity covers this loss if $\sigma p_\tau q_i\leq e_i$, or equivalently,
\begin{equation}
\ell_i \le \frac{1}{\sigma}.
\label{eq:exposed}
\end{equation}
We call a position \emph{exposed} if its initial leverage exceeds $1/\sigma$. Redistributing the cuts among unexposed positions leaves the loss to the exchange unchanged.

In the hour before deleveraging, mark prices fell by 5 to 28 percent across the 18 markets. At the highest price reached in each market over the next 24 hours, only 1.59 percent of the 39,482 short positions were exposed. These positions accounted for 0.70 percent of initial notional.

\begin{figure}[!htb]
\centering
\includegraphics[width=0.85\textwidth]{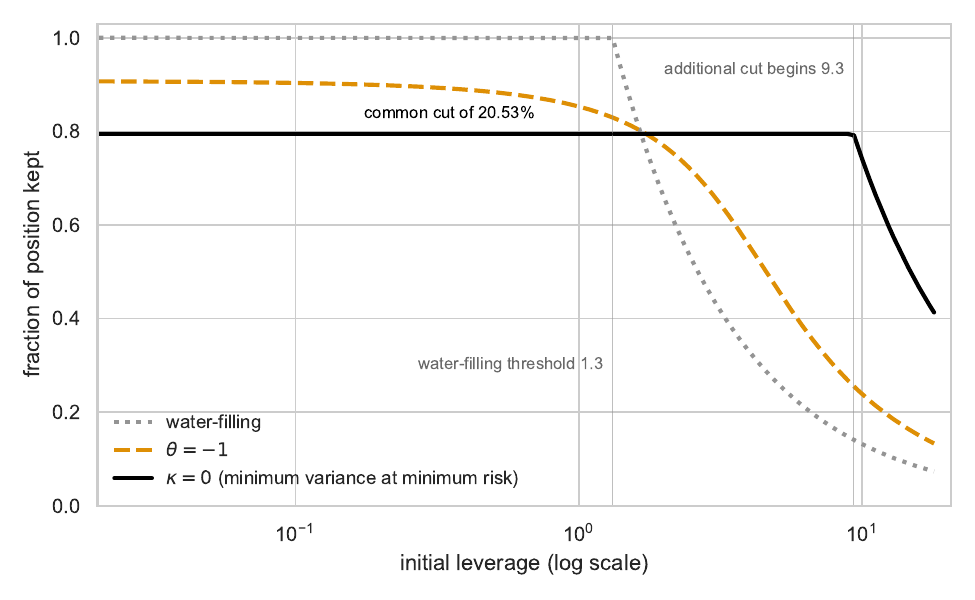}
\caption{Fraction of the initial short position retained in HYPE. The realized 24-hour peak was $1.1351\,p_\tau$. All three rules cut the aggregate position by 20.59 percent with zero uncovered loss. At $\kappa=0$, the cap of 7.40 on residual leverage starts to bind at an initial leverage of 9.32.}
\label{fig:mechanism}
\end{figure}

\textbf{An example from the HYPE market.} Hyperliquid cut the aggregate short position in HYPE by 20.59 percent. All three rules in Figure~\ref{fig:mechanism} give zero uncovered loss at the realized peak. Water-filling caps leverage at 1.315. Of the 8,144 positions, 7,154 are left untouched. The remaining 990 bear the entire reduction.

The price of HYPE went up by 13.51 percent. Equity therefore covers the loss at a residual leverage of up to 7.40. The common cut in \eqref{eq:minform} is 20.53 percent. An account requires a further cut only if its \emph{initial} leverage exceeds $7.4029/(1-0.2053)\approx9.32$.

Consider two accounts with initial leverages of 1 and 9. Under water-filling, the first account retains its entire position and the second retains 14.6 percent. Under $\theta=-1$, the two accounts retain 85.3 and 26.5 percent, respectively. At $\kappa=0$, both retain 79.5 percent.

\subsection{Sensitivity to the magnitude of the price rebound}
\label{sec:ladder}

\begin{figure}[!htb]
\centering
\includegraphics[width=0.80\textwidth]{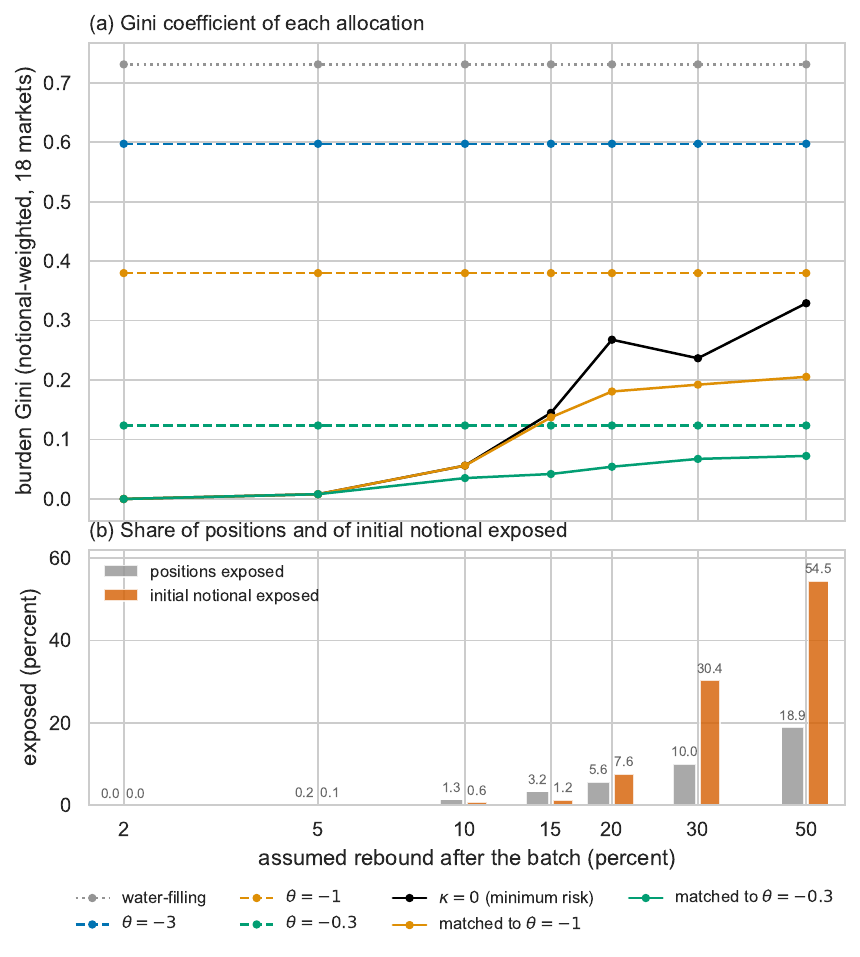}
\caption{Dispersion of cuts and exposure at seven fixed rebounds. Panel (a) averages Ginis across markets by initial notional. Each matched curve uses the loss of the corresponding $\theta$-rule in each market at each rebound. Panel (b) gives the share of positions exposed and their share of initial notional across all 18 markets.}
\label{fig:ladder}
\end{figure}

For $\theta=-1$, the cuts start to increase appreciably around a leverage of 1 (Section~\ref{sec:separable}). The cuts are the same for a 2 percent and a 50 percent rebound. The loss to the exchange can differ. At each of the seven rebounds, we match this loss separately in each market (Figure~\ref{fig:ladder}).

At a 2 percent rebound, only positions with leverage above 50 are exposed. The highest leverage in our sample is 41.55. So, proportional division gives zero uncovered loss and a Gini coefficient of zero.

At a 10 percent rebound, 1.33 percent of positions are exposed, accounting for 0.61 percent of initial notional. At 30 percent, the corresponding shares are 10.04 and 30.38 percent. At 50 percent, only 18.87 percent of positions are exposed, but they account for 54.53 percent of initial notional.

For the allocation matched to $\theta=-1$, the Gini increases monotonically, reaching 0.008 at 5 percent and 0.2055 at 50 percent. At minimum risk, the Gini falls from 0.27 at a 20 percent rebound to 0.24 at 30 percent and then rises to 0.33 at 50 percent. The loss on a fixed allocation cannot decrease with the rebound. The set of allocations that minimize this loss can change.

Across the 18 markets and seven rebounds, the matched allocation has a lower Gini than $\theta=-1$ in all 126 comparisons. Even at a 50 percent rebound, the reduction from 0.380 to 0.2055 is about 46 percent.

%% file: sec_axioms.tex
\section{Consistency, path independence, and incentives to split and merge accounts}
\label{sec:axioms}

Does an account face a different cut if we remove some of the other accounts or reach the target in two steps? We test both changes, as well as splits and mergers, in the 18 markets. We use the realized 24-hour path and the 24-hour paths simulated from the preceding month. In each test, we fix the price scenarios and $\kappa$ and recompute $R^{\min}$ and $R^{\mathrm{prop}}$. Table~\ref{tab:axioms} gives the results for $\kappa\in\{0,0.05,0.25,0.5\}$.

\subsection{Consistency and path independence}
\label{sec:axioms:cons}

\textbf{Consistency.} For each market and value of $\kappa$, we draw 20 subsets $M$ of the accounts. We include each account independently with probability $1/2$. We apply the rule to $M$ alone with target $\Ehat_M=\sum_{i\in M}r_i$ and compare the new residuals with the original $r_i$.

\textbf{Path independence.} Suppose the exchange revises the target after reducing the aggregate position to $\Ehat$. Following \citet{schlegel2026path}, we compare reaching the revised target in two steps with reaching it directly.

For a downward revision, we apply the rule to the residuals $r_i$ with target $0.95\,\Ehat$. For an upward revision, we restore part of the amount cut. The new target is
\[
\Ehat'=\Ehat+\min\{0.05\,\Ehat,\;0.5\,(Q-\Ehat)\}.
\]
We apply the rule to the amounts cut, $q_i-r_i$, with target $\Ehat'-\Ehat$ and add the amounts restored to the respective $r_i$. Both tests use the original equities.

\textbf{Measuring the change.} Let $h_i$ and $h_i'$ be the fractions cut from the initial position $q_i$ in the two allocations. For the accounts being compared, we compute the position-weighted mean absolute change,
\begin{equation}
M(h, h') = \frac{\sum_i q_i\, |h_i - h_i'|}{\sum_i q_i} = \frac{\sum_i |r_i - r_i'|}{\sum_i q_i},
\label{eq:M}
\end{equation}
and the largest change in the cut to an individual account,
\begin{equation}
M_\infty(h, h') = \max_i\, |h_i - h_i'|.
\label{eq:Minf}
\end{equation}
For the consistency test, we average $M(h,h')$ over the 20 subsets in each market and take the largest $M_\infty(h,h')$ across the subsets.

\textbf{Changes in the population.} At minimum risk, the rule is consistent by Proposition~\ref{prop:consistent}. Across the three positive values of $\kappa$, the largest mean change in any market was 0.28 percentage points on the realized path and 0.66 for the preceding month. Individual cuts changed by much more. On the realized path at $\kappa=0.05$, the cut to a position of 1,000 XRP worth \$2,150 fell from 68.6 to 23.0 percent when we restricted the batch to a subset.

\textbf{Revising the target.} The largest mean change in any market for either revision was 2.06 percentage points. On the realized path at $\kappa=0.25$, reaching the lower target in two steps increased the cut to an XRP position worth \$351,661 from 46.1 to 67.3 percent. Even at minimum risk, reaching the higher target in two steps reduced the cut to an XRP position worth \$181,671 from 64.8 to 30.8 percent.

\begin{table}[!htb]
\centering
\caption{Changes in cuts and positions retained across 18 markets. Panel A gives the unweighted mean of \eqref{eq:M} across markets, its maximum in parentheses, and the largest individual change \eqref{eq:Minf}, all in percentage points. The starred entries are numerical errors on positions worth \$0.36 and less than \$0.01, respectively. Panel B gives the number of profitable cases out of those tested and the largest gain as a percentage of the original or combined position.}
\label{tab:axioms}
\footnotesize
\setlength{\tabcolsep}{4pt}
\begin{tabular}{llrrrr}
\toprule
 & & \multicolumn{2}{c}{Realized path} & \multicolumn{2}{c}{Preceding month} \\
\cmidrule(lr){3-4}\cmidrule(lr){5-6}
\multicolumn{6}{l}{\textit{Panel A. Consistency and path independence}} \\
Test & $\kappa$ & Mean (max) & Individual & Mean (max) & Individual \\
\midrule
Downward path indep.\ & 0    & 0.02 (0.30) & 5  & 0.12 (0.96) & 5  \\
                           & 0.05 & 0.03 (0.38) & 14 & 0.21 (1.79) & 13 \\
                           & 0.25 & 0.05 (0.61) & 21 & 0.28 (1.69) & 15 \\
                           & 0.5  & 0.05 (0.65) & 20 & 0.25 (1.50) & 16 \\
Upward path indep.\ & 0    & 0.11 (1.24) & 34 & 0.31 (2.06) & 29 \\
                           & 0.05 & 0.10 (1.22) & 34 & 0.29 (2.05) & 28 \\
                           & 0.25 & 0.09 (1.04) & 21 & 0.19 (1.18) & 16 \\
                           & 0.5  & 0.06 (0.70) & 14 & 0.10 (0.51) & 11 \\
Consistency                & 0    & 0.00 (0.00) & 3.5$^{*}$ & 0.00 (0.00) & 8.6$^{*}$ \\
                           & 0.05 & 0.01 (0.10) & 46 & 0.04 (0.48) & 28 \\
                           & 0.25 & 0.02 (0.24) & 32 & 0.06 (0.66) & 14 \\
                           & 0.5  & 0.02 (0.28) & 22 & 0.06 (0.56) & 12 \\
\midrule
\multicolumn{6}{l}{\textit{Panel B. Splitting and merging accounts}} \\
Test & $\kappa$ & Profitable & Max gain & Profitable & Max gain \\
\midrule
Split (70:30)              & 0    &  23/341 &  0.9 &  23/571 &  2.0 \\
                           & 0.05 &  82/341 & 16.1 &  42/571 & 10.8 \\
                           & 0.25 & 127/341 & 12.5 &  67/571 & 10.5 \\
                           & 0.5  & 171/341 &  8.1 &  92/571 &  5.6 \\
Merge exposed pairs        & 0    &  43/168 & 10.6 & 105/283 & 10.9 \\
                           & 0.05 &  42/168 & 10.6 & 141/283 &  9.8 \\
                           & 0.25 &  38/168 & 10.6 & 135/283 &  9.2 \\
                           & 0.5  &  31/168 &  6.7 & 118/283 &  5.6 \\
\bottomrule
\end{tabular}
\end{table}

\subsection{Splitting a position across accounts}
\label{sec:axioms:split}

Splitting a position and its equity in the same proportion leaves the cuts unchanged (Section~\ref{sec:program}). Suppose a trader assigns 70 percent of the position and 30 percent of the equity to one account and the remainder to another. Can the trader retain more by doing this?

In each market, we take the 50 largest positions exposed at the highest scenario price, or all exposed positions if there are fewer than 50. We split one position at a time in the original batch. If the two accounts retain $r_{i_1}'$ and $r_{i_2}'$, the gain is
\begin{equation}
g_i^{\mathrm{split}} = \frac{r_{i_1}' + r_{i_2}' - r_i}{q_i}.
\label{eq:gsplit}
\end{equation}
We call a split or merger profitable if the gain exceeds $10^{-6}$. Profitability here refers to the additional position retained.

\textbf{Splitting at minimum risk.} By Corollary~\ref{cor:split}, no split can be profitable when the minimum risk is zero. On the realized path, only ZEC had positive minimum risk. With returns from the preceding month, XPL and ASTER did as well. In each test, all 23 profitable splits occurred in ZEC. The largest gains were 0.9 and 2.0 percent of the initial position, respectively.

\textbf{Splitting above minimum risk.} The number of profitable splits increased with $\kappa$ over the values tested. At $\kappa=0.5$, 171 of 341 splits were profitable on the realized path and 92 of 571 for the preceding month. The largest gains, 16.1 and 10.8 percent, respectively, occurred at $\kappa=0.05$.

On the realized path at $\kappa=0.25$, 127 splits were profitable. In all 127, the less leveraged account retained more than 30 percent of the original residual and the more leveraged account retained less than 70 percent. Relative to these shares, the former gained 6.2 percent of the initial position on average and the latter lost 1.0 percent. The net gain was 5.2 percent. Every $\theta$-rule with $\theta\leq0$ is split-proof \citep[Corollary~3.5]{schlegel2026path}.

\subsection{Merging accounts}
\label{sec:axioms:merge}

Merging an exposed account with an unexposed one allows the trader to use the excess equity in one account to cover part of the loss in the other. We also consider mergers of two exposed accounts.

In each market, we pair the positions selected for the split test in decreasing order of size, the first with the second, the third with the fourth, and so on. Separately, for each of the 25 largest exposed positions $i$, we select the least leveraged unexposed account $j$ satisfying $|\log(q_j/q_i)|<0.7$, if one exists. An unexposed account may occur in several pairs.

We replace one pair at a time in the original batch by an account with position $q_i+q_j$ and equity $e_i+e_j$. If this account retains $r_{ij}'$, the gain is
\begin{equation}
g_{ij}^{\mathrm{merge}} = \frac{r_{ij}' - r_i - r_j}{q_i + q_j}.
\label{eq:gmerge}
\end{equation}
Table~\ref{tab:merge} compares five allocation rules on the same pairs. We give equal weight to all the pairs, including those that retain less after merging.

\begin{table}[!htb]
\centering
\caption{Gains from merging accounts using 24-hour paths simulated from the preceding month. \emph{Positive} counts profitable mergers. The mean, 90th percentile (P90), and maximum are percentages of the combined initial position.}
\label{tab:merge}
\small
\begin{tabular}{lrrrrrrrr}
\toprule
 & \multicolumn{4}{c}{Two exposed accounts} & \multicolumn{4}{c}{One exposed and one unexposed account} \\
\cmidrule(lr){2-5}\cmidrule(lr){6-9}
Rule & Positive / 283 & Mean & P90 & Max & Positive / 337 & Mean & P90 & Max \\
\midrule
Water-filling & 19  & 0.4 & 0.0 & 22.6 & 301 & 31.4 & 51.7 & 58.9 \\
$\theta=-1$   & 228 & 0.6 & 1.4 & 15.2 & 337 & 22.0 & 41.4 & 50.3 \\
$\theta=-0.3$ & 276 & 0.5 & 1.2 & 11.6 & 337 &  9.3 & 23.3 & 36.4 \\
$\kappa=0$    & 105 & 1.2 & 5.4 & 10.9 & 236 &  7.2 & 20.6 & 32.9 \\
$\kappa=0.25$ & 135 & 0.4 & 2.4 &  9.2 & 261 &  3.8 &  9.7 & 19.0 \\
\bottomrule
\end{tabular}
\end{table}

\textbf{Two exposed accounts.} Of the 283 pairs, 19 benefited from merging under water-filling and 276 under $\theta=-0.3$. The mean gains were similar, 0.4 and 0.5 percent of the combined position. Across the five rules, the mean gains ranged from 0.4 to 1.2 percent. At $\kappa=0.25$, 135 pairs retained more after merging and 88 retained less ($g_{ij}^{\mathrm{merge}}<-10^{-6}$).

\textbf{One exposed and one unexposed account.} The mean gain rose to 31.4 percent under water-filling. Under $\theta=-1$, all 337 pairs benefited, with a mean gain of 22.0 percent. The smallest mean gains were 7.2 percent at $\kappa=0$ and 3.8 percent at $\kappa=0.25$.

The ordering was the same for the 199 such pairs on the realized path. The mean gains were 33.1 percent under water-filling, 25.9 percent under $\theta=-1$, and 11.6 percent under $\theta=-0.3$. At $\kappa=0$ and $\kappa=0.25$, they were 7.2 and 5.6 percent, respectively.

%% file: sec_audit.tex
\section{Auditing the deployed rule}
\label{sec:audit}

Which positions did Hyperliquid cut more than the others? We compare positions of similar leverage across margin modes and size groups. This follows the practice in the fairness literature of comparing decisions across groups conditional on a risk score \citep{kleinberg2017inherent,chouldechova2017fair}. Here leverage plays the role of the risk score.

\subsection{Conditional demographic parity}
\label{sec:audit:parity}

On isolated margin, the collateral backs one position. On cross margin, positions share the collateral in an account. For positions of similar leverage, is the mean percentage cut the same under the two margin modes? We ask the same question for positions of different sizes.

In each market, we rank positions by reconstructed leverage and divide them into five equal-count bands. Separately, we divide the positions into five equal-count groups by initial notional. For the margin comparison, we use the mode recorded in the snapshot. We exclude the 845 positions without a recorded mode from this comparison after forming the bands.

Let $S_{ga}$ contain the positions in group $a$ and leverage band $g$. For a set $S$, the position-weighted mean cut is $\bar h(S)=\sum_{i\in S}q_i h_i/\sum_{i\in S}q_i$. In each band, we take the difference between the largest and smallest group means. The conditional parity gap is
\begin{equation}
\Pi(r) = \sum_g w_g \Big[\max_a \bar h(S_{ga})-\min_a \bar h(S_{ga})\Big],
\label{eq:parity}
\end{equation}
where the maximum and minimum are over the groups present in band $g$. We omit bands with fewer than two groups. The weight $w_g$ is the share of eligible initial notional in band $g$ after these exclusions. We weight each market by its full initial notional.

\textbf{Margin mode.} Hyperliquid reduced 10,296 of 19,170 isolated positions (53.7 percent) and 1,983 of 19,467 cross-margin positions (10.2 percent). Of the 12,583 positions reduced in the full sample, only 22 were partially closed. Isolated positions accounted for 49.6 percent of positions with a recorded mode and only 1.57 percent of total short notional.

Within each leverage band, we subtract the mean cut on cross margin from that on isolated margin. The average difference was 37.2 percentage points. It was positive in 14 of the 18 markets. Taking the absolute value before averaging, as in \eqref{eq:parity}, gives 38.9 points (Table~\ref{tab:audit}).

\textbf{Position size.} The gap across size groups was 33.7 percentage points. After averaging across markets by initial notional, the smallest quintile had a larger mean cut than the largest in each leverage band. In the highest band, the two means were 48 and 18 percent. The cuts did not decrease monotonically with size.

\begin{table}[!htb]
\centering
\caption{Conditional parity gaps in percentage points. Both $\kappa$-rules use the realized 24-hour peak. Brackets give the 2.5th and 97.5th percentiles across resamples.}
\label{tab:audit}
\small
\setlength{\tabcolsep}{4pt}
\begin{tabular}{lrrrrr}
\toprule
Group & Hyperliquid & $\theta=-1$ & $\theta=-0.3$ & $\kappa=0$ & $\kappa=0.25$ \\
\midrule
Margin mode & 38.9 [24.4, 50.5] & 7.1 [2.4, 9.9] & 2.1 [0.8, 3.9] & 1.0 [0.1, 2.1] & 0.6 [0.1, 1.1] \\
Size & 33.7 [24.2, 42.5] & 7.1 [3.3, 9.5] & 2.3 [1.0, 3.3] & 0.6 [0.4, 1.0] & 0.6 [0.3, 0.8] \\
\bottomrule
\end{tabular}
\end{table}

Both gaps fall to 7.1 points under $\theta=-1$ and to about two points under $\theta=-0.3$. For the two constrained allocations, they range from 0.6 to 1.0 points. We obtain the intervals in Table~\ref{tab:audit} by resampling positions with replacement within each market, keeping their group labels and leverage bands, and recomputing the alternative allocations on each resample (Appendix~\ref{app:sampling}).

\subsection{Sensitivity to the measure of risk}
\label{sec:audit:risk}

Suppose isolated positions cluster near the upper end of each band. Even a rule based only on leverage can then give them a larger mean cut. We used 5, 10, 20, and 50 bands.

For $\theta=-1$, the margin gap fell from 7.1 percentage points with five bands to 1.9 with ten and 0.4 with fifty. For Hyperliquid, the gap ranged from 38.9 to 41.7 points. With 50 bands, the mean cut on isolated margin was larger in 16 markets.

Equation~\eqref{eq:ealloc} assigns the same leverage to all positions in an account. We do not observe the collateral on each isolated position. We therefore regroup the 38,637 positions with a recorded mode by leverage setting, profit per dollar of notional, profit per dollar of implied initial margin, and profit relative to account equity. We use five bands for the three profit measures. The leverage setting takes few distinct values, so combining repeated quantile boundaries leaves between one and four bands per market. The signed differences are 23, 24, 20, and 27 percentage points, respectively. The absolute gaps are 26, 27, 25, and 30 points.

\begin{figure}[!htb]
\centering
\includegraphics[width=0.81\textwidth]{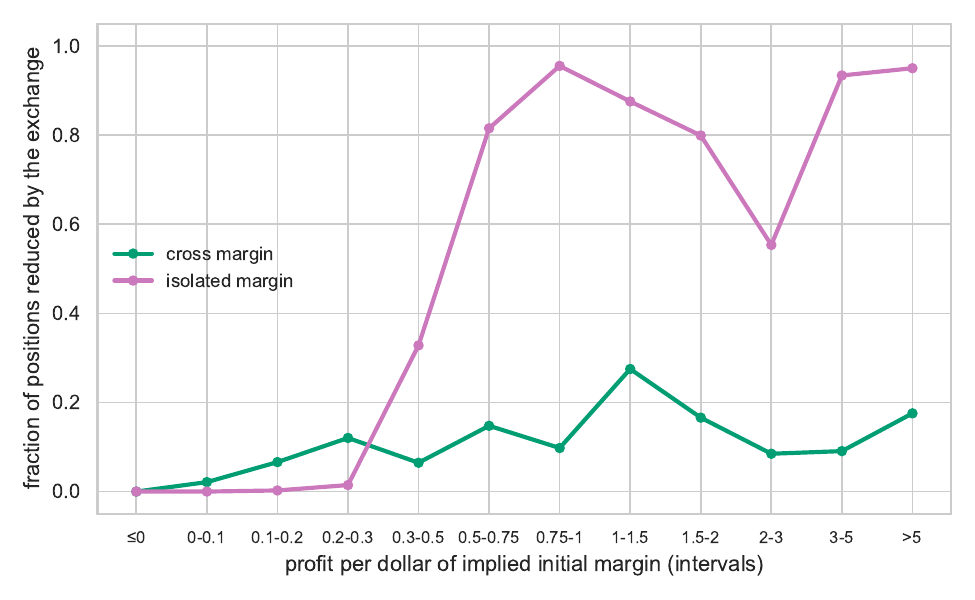}
\caption{Fraction of positions reduced by Hyperliquid. We pool the 38,637 positions with a recorded mode across the 18 markets. Each position has equal weight. We count any reduction, including a partial closure.}
\label{fig:audit}
\end{figure}

For a short position with entry price $p_i^{\mathrm{entry}}$ and leverage setting $L_i$, the profit per dollar of implied initial margin is $(p_i^{\mathrm{entry}}-p_\tau)L_i/p_\tau$. Figure~\ref{fig:audit} shows how often Hyperliquid reduced a position at different values of this ratio.

In the interval $(0.5,0.75]$, Hyperliquid reduced 81.5 percent of isolated positions and 14.8 percent of cross-margin positions. The rate on cross margin was below 28 percent in every interval.

To account for differences in market composition, we keep markets with both modes in each interval. We weight each market by its combined position count for both groups. Above 0.5, the resulting rates range from 78 to 92 percent on isolated margin and from 11 to 32 percent on cross margin. In $(2,3]$, the isolated rate rises from 55 to 81 percent after reweighting. These comparisons do not identify Hyperliquid's ranking rule or the causal effect of margin mode.

%% file: sec_discussion.tex
\section{Discussion}
\label{sec:discussion}

\textbf{Choosing a deleveraging rule.} Suppose an exchange wants the equity of each short account to cover a 20 percent price rebound. The leverage after deleveraging can be at most five. So, account $i$ can retain at most $\min\{q_i,5e_i/p_\tau\}$. If the sum of these amounts is at least $\Ehat$, the exchange can use \eqref{eq:minform}. It applies a common percentage cut and caps the remaining leverage at five. It chooses the cut so that the residuals sum to $\Ehat$.

Alternatively, the exchange can specify a distribution of peak prices and a bound on the average uncovered loss in the tail. At minimum risk, the rule is consistent for any fixed finite distribution (Proposition~\ref{prop:consistent}). When the minimum is zero, it is also split-proof (Corollary~\ref{cor:split}). In ZEC, the minimum was positive and some splits were profitable even at minimum risk.

\textbf{Estimation of risk.} We use the same price scenarios to choose the allocation and measure its risk in Section~\ref{sec:frontier}. Two allocations with the same CVaR on these scenarios may have different CVaRs on an independent sample. At $\beta=0.95$, only 15 of the 300 simulated paths enter the risk constraint. Only the distribution based on the preceding month could have been estimated at the time of the batch. Using a single rebound avoids estimating a distribution, but the exchange still has to choose the size of the rebound.

\textbf{Margin and portfolio effects.} We divide the equity of an account among its positions in proportion to marked notional. For an isolated position, the amount assigned by \eqref{eq:ealloc} may differ from the collateral actually posted. On cross margin, a gain on one position can offset a loss on another. We ignore these offsets in the replay.

Let $X_i$ be the net loss on account $i$'s portfolio in a given joint price scenario. The uncovered loss $[X_i-V_i(\tau)]_+$ is still convex in the residual positions. A price movement that results in a loss for one account may result in a gain for another. The scenarios in the tail of the aggregate loss can then depend on the allocation. In this case, Lemma~\ref{lem:sep} need not hold.

\textbf{Subsequent intervention.} We compute the largest uncovered loss over 24 hours assuming that positions remain unchanged after the batch. A trader may add collateral or reduce a position. The exchange may liquidate it before the price reaches its peak. The loss ultimately incurred depends on these decisions and on the timing and execution prices of liquidations.

We replay one batch in each market. Even at minimum risk, reaching a target in two steps can change individual cuts (Section~\ref{sec:axioms}). We held equities and price scenarios fixed in this test. We cannot infer how the cuts would change over successive rounds as positions, equities, and prices change.

\textbf{Evidence from one event.} The 18 markets differ in account composition and in the fraction cut. All were deleveraged during the same decline on one exchange. The snapshot records margin mode about 71 minutes before the first batch. We do not observe subsequent changes in margin mode or the collateral on each isolated position. The gaps in Section~\ref{sec:audit} are descriptive.

The intervals in Table~\ref{tab:audit} measure sensitivity to the composition of the sample. Resampling separately within each market breaks the link between positions held by the same account in different markets. We cannot tell from this event how often the disparity recurs.

%% file: sec_related.tex
\section{Related work}
\label{sec:related}

\textbf{Auto-deleveraging.} The two papers most closely related to ours are \citet{campbell2026risk} and \citet{schlegel2026path}. In the single-asset, isolated-margin model, \citeauthor{campbell2026risk} show that water-filling minimizes the aggregate uncovered loss at every price. They also show that a continuum of allocations may minimize CVaR. Of these, we select the allocation with the smallest position-weighted variance of percentage cuts. Proposition~\ref{prop:consistent} shows that this choice preserves consistency.

\citet{schlegel2026path} characterize the rules that satisfy equal treatment of equals, continuity, consistency, and path independence. These rules form an extended log-exponential family. Imposing homogeneity gives a one-parameter family of finite rules. Its split-proof members interpolate between water-filling and proportional division. Using the deleveraging event of 10 October 2025 on Hyperliquid, they examine how risk and the dispersion of cuts vary with $\theta$. They propose using historical batches to choose a $\theta$ that meets a given risk bound.

We use their model, measures of dispersion, and replay design. In each market, we fix the amount cut by Hyperliquid and the risk of a given $\theta$-rule. How much more evenly can the exchange distribute the cuts if it can choose any feasible allocation at this risk? Section~\ref{sec:frontier} measures this difference. Section~\ref{sec:axioms} examines consistency, path independence, and the incentives to split or merge accounts.

\citet{chitra2025adl} shows that exchange solvency, exchange revenue, and fairness to traders are incompatible under the conditions of his model. His capped pro-rata rule limits the haircut on a trader's endowment \citep[Section~6]{chitra2025adl}. In \eqref{eq:minform}, the assumed price rebound limits the position a trader can retain when zero loss is feasible and required. \citet{chitra2026online} study how much of a shortfall to cover in each round and which traders' profits to reduce. We take the amount to be cut in a single batch as given.

\textbf{Claims and rationing.} If we ignore equity, the initial position of an account is its claim and the target $\Ehat$ is the amount available for division \citep{oneill1982problem,aumann1985game,thomson2003axiomatic}. \citet{young1987dividing} relates consistency to parametric allocation rules and additively separable objectives. \citet{kaminski2006parametric} extends the parametric representation to more general types of claimants.

In Proposition~\ref{prop:separable}, we use Young's construction to obtain the penalty for each finite $\theta$-rule. Given $\theta$, the initial position and equity determine the penalty for retaining a given amount. In \eqref{eq:B}, the multiplier on the risk constraint depends on the entire batch.

\textbf{Fairness in resource allocation.} \citet{bertsimas2011price} define the price of fairness as the loss in aggregate efficiency from imposing a fairness requirement. We hold risk fixed and measure the reduction in the dispersion of cuts. \citet{williamson2019fairness} apply a risk measure to losses across groups. We apply CVaR to uncovered losses across price scenarios and measure the dispersion of cuts across accounts separately.

\textbf{Auditing allocation decisions.} \citet{alves2023survey} survey individual and group fairness criteria. In Section~\ref{sec:audit}, we adapt conditional demographic parity to the fraction of a position cut. We compare position-weighted mean cuts across margin modes and size groups within each leverage band. Two groups with the same mean cut can have different distributions of cuts.

%% file: sec_appendix.tex
\appendix
\section{Replication details}
\label{app:replication}

\subsection{Construction of price scenarios}
\label{app:scenarios}

\textbf{Realized price path.} The last one-minute Hyperliquid mark in our data is at $t_0=$ 23:59 UTC on 10 October 2025. Thereafter, we use the minute highs of Binance USDT-margined perpetual futures. We index Binance minutes by their opening times. Let $p_{t_0}^{\mathrm B}$ be the Binance close for the minute starting at $t_0$. For $t>\tau$, the price series is
\begin{equation}
\tilde{p}_t =
\begin{cases}
p_t^{\mathrm{HL}}, & t \le t_0, \\[6pt]
\dfrac{p_{t_0}^{\mathrm{HL}}}{p_{t_0}^{\mathrm{B}}}\, p_t^{\mathrm{B,high}}, & t > t_0
\end{cases}.
\label{eq:splice}
\end{equation}
The peak price on the realized path is
\begin{equation*}
p^\star = \max\Big\{ p_\tau,\; \max_{\tau < t \le \tau + \Delta} \tilde{p}_t \Big\}.
\end{equation*}
The Hyperliquid mark lagged the decline on Binance during the crash. For HYPE, the peak is $1.50\,p_\tau$ if we join the two series at the batch and $1.14\,p_\tau$ if we join them at 23:59 UTC. Nine markets accounting for 87.0 percent of initial notional peaked before the series were joined. This count includes IP, whose price never returned to the batch price within the horizon, so that its peak is the batch price itself. Replacing subsequent highs with closes changed the peak-to-batch price ratio by at most 0.007 at the reported precision.

\textbf{Resampling returns.} We select the Binance minutes with opening times in $(\tau-30\text{ days},\tau]$ or $(\tau,\tau+7\text{ days}]$. Within each window, we take successive differences of the log closing prices. Starting with the first return, we form nonoverlapping blocks of 240 returns and discard the incomplete final block. A full 30-day window gives 179 blocks. The 239 discarded returns include the return for the minute containing the batch. ASTER's shorter trading history gives 128 blocks.

For each path $s$, we draw six blocks independently with replacement and join them in the order drawn. Let $z_{s,j}$ be the $j$th return. Starting at $p_\tau$, the peak price over $T=1{,}440$ minutes is
\begin{equation}
p_s = p_\tau \exp\Big( \max_{0 \le k \le T} \sum_{j=1}^{k} z_{s,j} \Big),
\label{eq:bootpeak}
\end{equation}
where the sum at $k=0$ is zero. For both realized and simulated paths, the code stores the maximum over observations after the batch. Including the starting price in the above definitions leaves the uncovered loss unchanged since it is zero at any price at or below $p_\tau$.

We initialize NumPy's \texttt{default\_rng} with seed zero for each market and window. We draw a $300\times6$ array of block indices, one row per path. All rules use the same 300 equally likely paths. Only the 15 highest peaks enter $\cvar_{0.95}$ (Lemma~\ref{lem:sep}). The five-seed comparison in Section~\ref{sec:frontier:sets} also uses seeds 1 through 4. For Section~\ref{sec:scenarios}, we compute the mean and 95th percentile of the peak-to-batch price ratio in each market with seed zero and average them by initial notional.

\subsection{Numerical implementation}
\label{app:computation}

\textbf{Allocation rules.} For water-filling and the finite $\theta$-rules with $\theta<0$, we use 200 iterations of bisection to meet the target. We search over $[0,1+\max_i\ell_i]$ for the leverage cap and $[0,1]$ for $\lambda$ in \eqref{eq:clearing}, respectively.

\textbf{Solver.} We solve \eqref{eq:P} in CVXPY using Clarabel. In each market, we convert positions and the target to dollars at $p_\tau$. We divide these amounts, equities, and the risk bound by the mean initial notional $a=p_\tau Q/|N|$. We divide prices by $p_\tau$. This scales the loss and the bound by the same factor and leaves percentage cuts unchanged.

For $(p_s-p_\tau)q_i\leq e_i$, the uncovered loss is zero for every feasible residual. We omit these terms. We clip the residuals returned by the solver to $[0,q_i]$ and rescale them to sum to $\Ehat$.

\textbf{Account updates.} In Section~\ref{sec:reconstruction}, each fill updates the signed position and adds realized profit or loss net of fees to cash. The entry price is the fill price on opening or reversing a position. When adding to a position, we take the quantity-weighted average of the previous entry price and the fill price. A partial close leaves the entry price unchanged. Cash also reflects funding, deposits, withdrawals and fees, transfers, vault flows, and commissions.

\textbf{Upward path independence.} We exclude accounts with $q_i-r_i\leq10^{-9}\max_j q_j$ from the restoration step in Section~\ref{sec:axioms:cons}.

\subsection{Sampling procedures}
\label{app:sampling}

\textbf{Consistency.} In each market, we initialize NumPy's \texttt{default\_rng} with seed zero. We draw 20 new subsets for each $\kappa$ in the order $0,0.05,0.25,0.5$. Each account is included if its uniform draw on $[0,1)$ is below $1/2$. We skip subsets with fewer than two accounts.

\textbf{Audit.} We form the bands in Section~\ref{sec:audit} from the ranks of the available values in each market, breaking ties in input order. We then restrict the margin comparison to positions with a recorded mode. For the recorded leverage setting, we take quantiles of the values directly and drop repeated boundaries. For the counts in Section~\ref{sec:audit:parity}, a position is fully closed if its residual is at most $10^{-9}$ units. Figure~\ref{fig:audit} includes the right endpoint of each interval.

In each market, we sample positions uniformly with replacement, keeping the sample size fixed. Each sampled position carries the size class, leverage band, and margin mode assigned to it in the original population, and each market keeps its original weight. The target is the sum of the observed residuals of the sampled positions. We retain the observed cuts and recompute the alternative allocations. We initialize NumPy's \texttt{default\_rng} with seed zero in each market. We use 300 resamples for Hyperliquid and the $\theta$-rules and the first 100 for the constrained rules.